\documentclass{article}

\usepackage{amsmath, amssymb, amsthm}
\usepackage{graphicx}
\usepackage{booktabs}
\usepackage[margin=2.5cm]{geometry}
\usepackage{hyperref}
\usepackage{caption}
\usepackage[authoryear,round,semicolon]{natbib}

\title{SW-CAST: \textbf{S}olar \textbf{W}ind \textbf{C}onvolutional--\textbf{A}ttention
\textbf{S}patio-\textbf{T}emporal Forecaster}
\author{Yaroslav Egorov \inst{1,2}, V.G. Fainshtein \inst{1}}

\makeatletter
\providecommand{\inst}[1]{\textsuperscript{#1}}
\providecommand{\institute}[2][]{\g@addto@macro\@author{\\[0.8em]\normalfont\normalsize #2}}
\makeatother
\institute[shortinst]{\inst{1}  Institute of solar-terrestrial physics SB RAS, Irkutsk, Russia \\ \normalsize\inst{2} Yandex School of Data Analysis, Moscow, Russia}

\date{}

\begin{document}
\maketitle

\begin{abstract}
Forecasts of the solar wind at Earth begin near the Sun, where heliospheric models require an inner boundary condition that no spacecraft measures routinely. Coronal models infer this boundary from photospheric magnetograms, which sample only the Earth‑facing hemisphere; magnetic geometry is then converted into wind speed through empirical relations calibrated on limited data. The resulting forecasts misplace high‑speed stream arrivals by days and incur speed errors of order $100$~km\,s$^{-1}$. Here we show that the inner boundary can instead be learned directly from solar wind already measured at Earth.

SW‑CAST couples a convolutional encoder with a Transformer to map 27~days of past near‑Sun wind profiles—reconstructed from near‑Earth observations by inverse backmapping—onto the equatorial boundary profile of a future day, which the HUXt model then maps to 1~AU. Trained on 1996–2016, validated on 2017–2019, and evaluated on an out-of-sample benchmark during Solar Cycle~25 (2020–2025), SW‑CAST predicts daily‑mean speed five days ahead with a root‑mean‑square error (RMSE) of $76.6$~km\,s$^{-1}$ against ICME-free daily-mean OMNI.

Unlike point‑forecast networks, SW‑CAST returns a boundary condition into which transients can be inserted: in a single-event retrospective coupling demonstration, superposing six catalogued coronal mass ejections for the May~2024 superstorm reproduces the storm surge and reduces the 1~AU RMSE against raw OMNI from $170$ to $73$~km\,s$^{-1}$. Past solar‑wind measurements alone can therefore anchor interpretable, propagation‑ready forecasts of the equatorial ambient wind and provide the background medium required for coupled ambient--CME propagation.
\end{abstract}

\section{Introduction}

The Sun releases magnetized coronal plasma continuously as a supersonic solar
wind~\citep{parker1958dynamics,hundhausen1972coronal,cranmer2019tests}. This outflow advects the
solar magnetic field into interplanetary space, where solar rotation winds it into the spiral
configuration of the interplanetary magnetic field (IMF)~\citep{parker1963interplanetary,weber1967angular}.
Coronal mass ejections (CMEs) superimpose transient ejecta upon this flow.
Between such transients, the large-scale structure evolves slowly relative to the solar rotation
period; this component is conventionally termed the ambient, or quasi-stationary, solar
wind~\citep{cranmer2017solar}.

Two speed regimes are customarily distinguished within the ambient wind, although no single
threshold separates them. \citet{cranmer2017solar} assign slow wind to $250$--$450$~km\,s$^{-1}$ and
fast wind to $450$--$800$~km\,s$^{-1}$, whereas other studies adopt boundaries as low as
$400$~km\,s$^{-1}$ or as high as $500$~km\,s$^{-1}$~\citep{abbo2016slow}. The present work adopts
$400$~km\,s$^{-1}$ at 1~AU. Above this threshold, fast wind is understood to originate predominantly
in the interiors of large coronal holes (CHs). Below it, slow wind admits several candidate sources
whose relative contributions remain unresolved: the streamer belt, pseudostreamers, active-region
outflows, and CH boundaries~\citep{abbo2016slow,wang2024}. A CH is defined by its open magnetic
topology. Plasma escapes along that field, and the consequent reduction in electron density---and
hence in emission measure---renders the region dark in extreme-ultraviolet (EUV) and X-ray images;
a lower characteristic temperature further depresses the emission~\citep{heinemann2019,hofmeister2022,cranmer2017solar}.

Solar rotation brings fast streams into contact with the slower wind emitted ahead of them. At the
interface, plasma is compressed and the magnetic field enhanced, forming a stream interaction
region (SIR). Structures persisting beyond one rotation are designated corotating interaction
regions (CIRs), which develop forward--reverse shock pairs at larger heliocentric
distances~\citep{richardson2018,gosling1999formation,riley2012}. CIRs, the high-speed streams (HSSs)
trailing them, and CMEs constitute the principal drivers of geomagnetic activity, with documented
consequences for satellites, power grids, and communication systems~\citep{bothmer2007space,schrijver2015understanding}.
Their relative importance is modulated by the solar cycle. HSSs and
CIRs account for most recurrent, moderate activity during the declining and minimum phases, whereas
CME-related transients are responsible for the majority of intense storms near
maximum~\citep{richardson2000sources,tsurutani2006corotating,zhang2007solar}. Forecasting the
arrival time and speed of these structures at Earth therefore remains a central objective of space
weather research~\citep{owens2017,owens2026dynamical}.

Operational pipelines construct such forecasts through a sequence of coupled models. Photospheric
magnetograms from GONG or SDO/HMI constrain a coronal model, most commonly a potential field source
surface (PFSS) extrapolation~\citep{altschuler1969,schatten1969} coupled to the empirical
Wang--Sheeley--Arge (WSA) relation. The PFSS solution extends the field to a source surface,
conventionally placed at $2.5~R_\odot$. The WSA relation then prescribes a speed at the outer
coronal boundary, typically $5$--$21.5~R_\odot$, from two geometric
diagnostics: the expansion factor of each open flux tube, and the angular distance of its footpoint
from the nearest CH boundary~\citep{wang1990,arge2003,jones2024,kumar2025role}. A heliospheric
model propagates this boundary outward, either a three-dimensional magnetohydrodynamic (MHD) model
such as ENLIL or EUHFORIA~\citep{odstrcil2003,pomoell2018}, or a computationally economical
reduced-physics surrogate such as the Heliospheric Upwind eXtrapolation with time dependence
(HUXt)~\citep{owens2020huxt,barnard2022huxt}.

Each stage inherits uncertainty from its predecessor, and the first is the least constrained.
Magnetographic coverage is largely restricted to the Earth-facing hemisphere, so flux-transport and
assimilation schemes such as ADAPT and HipFT must estimate the far-side and polar
fields~\citep{arge2013adapt,caplan2025}. These estimates propagate through a current-free
extrapolation and an empirical speed relation, and the associated errors are not removed by either
step~\citep{rileyRolePlayedMagnetic,heinemann2025quantifying,majumdar2025what}. Even for a fixed
input map, modest changes in implementation or parameter choice yield appreciable local differences
in predicted speed~\citep{jones2024}, and recalibration of the WSA coefficients against near-Sun
measurements does not consistently improve forecasts at Earth~\citep{samaraCalibratingWSAModel2024}.
The cumulative discrepancy is substantial: coronal-model reconstructions misplace structure arrival
by of order days and depart from observed speeds by approximately
$100$~km\,s$^{-1}$~\citep{owens2026backmapping,reiss2016verification}, exhibit a systematic positive
speed bias, and over-predict HSS occurrence by roughly $30\%$~\citep{owens2026dynamical}. Full 3D MHD
simulation remains prohibitively expensive for large ensembles or real-time assimilation, which
motivates reduced-physics surrogates such as HUXt~\citep{barnard2022huxt,owens2020huxt}; variational
schemes have recently been developed to update their inner boundary from in situ
observations~\citep{lang2021huxt}.

Empirical and machine-learning approaches circumvent the coronal chain by relating solar
observations directly to the wind at 1~AU. The Empirical Solar Wind Forecast (ESWF) converts CH
fractional area within a central-meridian slice into the speed expected approximately four days
later~\citep{vrsnak2007,rotter2015real}. Automated segmentation, including convolutional neural
networks, now supplies these areas without manual intervention~\citep{illarionov2020,jarolimMultichannelCoronalHole2021a}.
\citet{milosic2023} introduced a pile-up scheme representing
stream interaction, together with dynamic intensity thresholding and co-latitude weighting,
releasing ESWF~3.2. Across 294 HSSs, this version constrains peak arrival to a mean absolute error
(MAE) of $37.6$~h and peak speed to $91.1$~km\,s$^{-1}$; the median per-event correlation increases
from $0.35$ to $0.40$, and correctly forecast peaks increase by $13.9\%$ relative to ESWF~2.0.
Alternative formulations regress speed on solar features directly. \citet{lin2024} applied a
convolutional network to PFSS source-surface maps, obtaining an RMSE of
$80.8 \pm 4.8$~km\,s$^{-1}$. \citet{collin2025} fitted polynomial regression to gridded EUV CH areas
and 27-day persistence, obtaining $68.1$~km\,s$^{-1}$ over 2010--2019. \citet{ahn2025} combined EUV
imagery with recent in situ speed in a deep network, obtaining $68.6$~km\,s$^{-1}$ at a correlation
of $0.69$. Such models thus attain accuracies comparable to, or exceeding, those of operational
coronal chains, at $60$--$80$~km\,s$^{-1}$ RMSE.

Accuracy at a single location, however, does not constitute a boundary condition. Each of these
models reproduces a point time series, and each isolates the ambient component by masking
interplanetary CME (ICME) intervals against an external catalogue~\citep{collin2025,ahn2025,lin2024}.
None predicts CMEs or represents them physically. None returns a spatially resolved
field, and none can therefore serve as the ambient medium through which a CME propagates, or
support forecasts at other longitudes and latitudes. A physically consistent framework instead
predicts the ambient wind separately and injects CMEs as time-dependent transients at the inner
boundary~\citep{owens2026backmapping}, where heliospheric-imager observations may further constrain
their arrival~\citep{barnard2020ensemble}. What is required is a formulation that preserves the
accuracy of these data-driven models while returning a boundary suitable for heliospheric
propagation.

Specification of that boundary constitutes the principal bottleneck~\citep{owens2017,owens2026backmapping}.
Coronal models derive it from incomplete magnetic observations through
empirical mapping, and even the choice of source-surface and interface radii materially affects the
result~\citep{meadors2020particle}. Backmapping derives it from measurements instead. Near-Earth
speeds are mapped ballistically back to the inner heliosphere, with corrections for
continued acceleration and for solar rotation during transit; a convolutional network trained on
synthetic HUXt solutions subsequently removes the stream-interaction
distortion~\citep{owens2026backmapping}. Operated as a forecast, this InSitu-HUXt scheme maintains a
speed MAE near $65$~km\,s$^{-1}$ out to 27-day lead, against approximately $85$~km\,s$^{-1}$ for
WSA-HUXt at its optimal ${\sim}4$-day lead, while remaining essentially
bias-free~\citep{owens2026dynamical}. The present study introduces SW-CAST, a convolutional--attention
spatio-temporal model that maps a sequence of past backmapped boundary profiles to the HUXt inner
boundary at $21.5~R_\odot$, and evaluates whether
backmapped observations alone can specify that boundary with sufficient accuracy for propagation
to 1~AU.

% ======================================================================
\section{Data and Methods}
\label{sec:methods}

\subsection{OMNI in-situ data}
\label{sec:methods:omni}
We use hourly OMNI solar-wind speed observations~\cite{king2005omni} from
February~1996 to August~2025, covering Solar Cycles~23, 24 and~25, aggregated
to daily averages. Because the pipeline requires no magnetograms or
coronal-model output, inverse backmapping can be applied to the full record:
10,822 days spanning three solar cycles. Section~\ref{sec:results:dataextent}
examines how this extended sample affects generalisation. At 1~AU, forecasts
are verified against daily means of the same OMNI record; whether the
verification target retains or removes ICME intervals is stated with each
experiment.

\subsection{The HUXt solar wind model}
\label{sec:methods:huxt}
The Heliospheric Upwind eXtrapolation with time dependence
(HUXt)~\cite{owens2020huxt, barnard2022huxt} is a reduced-physics solar-wind
model that serves as an efficient surrogate for three-dimensional
magnetohydrodynamic (MHD) simulations. It drives both directions of our
pipeline: the backmapping from 1~AU and the forward propagation to Earth.

HUXt treats the wind as one-dimensional, incompressible, purely radial
hydrodynamic advection, neglecting magnetic and gravitational forces, so the
momentum equation reduces to the inviscid Burgers' equation,
\begin{equation}
\frac{\partial V_r}{\partial t} + V_r \frac{\partial V_r}{\partial r} = 0,
\label{eq:burgers}
\end{equation}
where $V_r$ is the radial speed, $t$ is time, and $r$ is heliocentric
distance. This approximation is justified above the Alfv\'en and sonic
critical points, where the flow characteristics point outward: downstream
conditions cannot influence the inner boundary, and radial advection
dominates~\cite{owens2020huxt}. Pressure gradients still act locally---they
drive the wind's residual acceleration---and HUXt reinstates them empirically
through the acceleration profile of Eq.~(\ref{eq:huxt_accel}), fitted to MHD
simulations~\cite{riley2011acceleration}; the profile asymptotes with
distance, with most of the acceleration completed inside
$100~R_\odot$~\cite{owens2026backmapping}. The model has no azimuthal or
meridional coupling: multi-dimensional solutions are assembled from
independent radial columns.

Equation~(\ref{eq:burgers}) is solved with a first-order upwind
scheme~\cite{owens2020huxt, barnard2022huxt} on a radial grid of spacing
$\Delta r = 1.5~R_\odot$ from the inner boundary at $21.5~R_\odot$ to
$r_{\max}=240~R_\odot$, with 128 equally spaced longitude bins. The domain is
initialised at a uniform $400$~km~s$^{-1}$~\cite{owens2020huxt}. Earth's orbit
($215~R_\odot \approx 1$~AU) lies inside the domain, and observer series are
extracted at Earth's position in the equatorial plane; the model therefore
represents the ecliptic wind and does not resolve Earth's
$\pm 7^\circ$ heliographic-latitude excursions.

Two properties make HUXt suitable for this study: accuracy and speed.
Against the HelioMAS MHD model over 578 Carrington rotations spanning more
than 40 years, its equatorial mean absolute error is
$25.6$~km~s$^{-1}$ ($6.4\%$), and for identical boundary conditions CME
arrival times agree to within 0--4~hours~\cite{owens2020huxt}. Its
slow-to-fast transitions are sharper than in MHD solutions because the
pressure forces that physically smooth stream interfaces are absent from the
model. A 27-day simulation costs about $0.05$~s on a desktop CPU, against
30--60~min for a three-dimensional MHD model on a
GPU~\cite{owens2020huxt}---cheap enough for the daily re-forecasts and seed
ensembles used here.

\subsection{Inverse backmapping: 1~AU to $21.5~R_\odot$}
\label{sec:methods:backmapping}
\begin{figure}[t]
\centering
\includegraphics[width=0.99\textwidth]{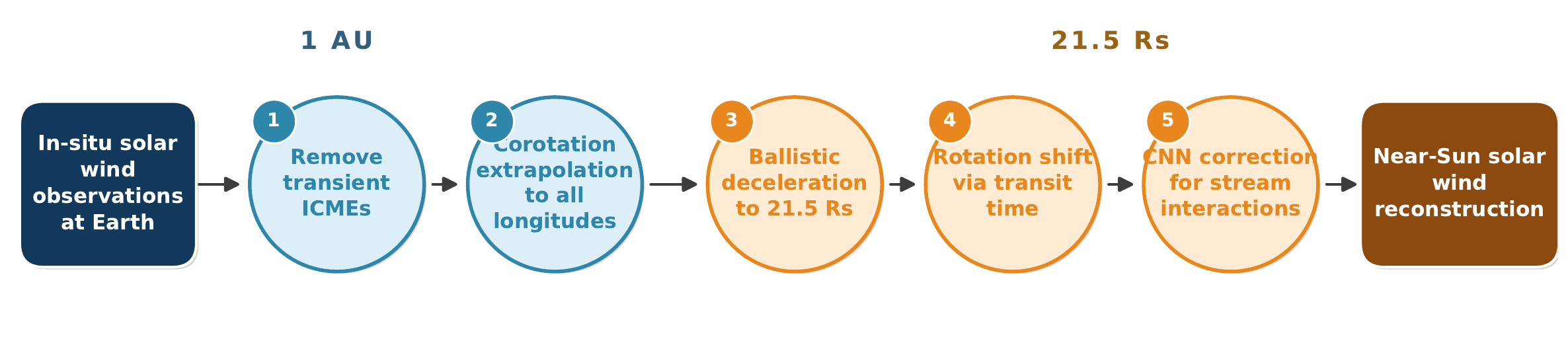}
\caption{Inverse backmapping from 1~AU to the $21.5~R_\odot$ inner
boundary~\cite{owens2026backmapping}, spanning the 1~AU (blue) and
$21.5~R_\odot$ (orange) domains. Five steps turn in-situ observations at
Earth into the boundary condition: (1)~ICME removal~\cite{richardson2010icme}
with gap interpolation; (2)~rigid corotation to full 128-longitude coverage;
(3)~inverse acceleration (Eq.~\ref{eq:backmap_invert}, $\sim$13\% speed
reduction); (4)~longitudinal rotation by the transit time
(Eq.~\ref{eq:rotation_corr}); and (5)~CNN correction of neglected stream
interactions (MAE down 49\%, to $9.5$~km~s$^{-1}$). The output is the near-Sun
reconstruction $V_{21.5}(t,\phi)$ on the HUXt grid, ready for forward
propagation to 1~AU.}
\label{fig:backmap}
\end{figure}

The boundary profiles $V_{21.5}(t,\phi)$ are obtained by backmapping OMNI
observations from 1~AU to the inner boundary, following Owens et
al.~\cite{owens2026backmapping}. Because HUXt advects independent radial
columns, the mapping can be run in reverse: each 1~AU measurement is traced
back to the boundary longitude from which it originated. This is a kinematic
backmapping, not a formal inversion of Eq.~(\ref{eq:burgers})---shocks make
the forward problem irreversible---and it anchors the boundary to the wind
actually observed at Earth. Five steps, shown in Figure~\ref{fig:backmap},
turn the observations into a boundary condition.

\paragraph{Step 1: remove transients.}
Propagating an ICME backward as ambient wind would imprint spurious
corotating fast streams at unrelated longitudes~\cite{owens2026backmapping}.
Using the Richardson and Cane catalogue~\cite{richardson2010icme}, we excise
OMNI speeds from 0.1~days before the ICME shock to 1~day after its trailing
edge and fill the gaps by linear interpolation. Two caveats qualify the
operational causality of this step: the catalogue is a research product
assembled after the fact (an operational system would substitute a
near-real-time list such as DONKI~\cite{owens2026dynamical}), and gap-filling
uses the first valid observation after each trailing edge, which can lie
slightly beyond the transit-time bound for the freshest profiles; the safety
margin of Section~\ref{sec:methods:bases} absorbs these cases.

\paragraph{Step 2: reconstruct longitudinal coverage.}
OMNI samples a single heliographic longitude at any instant, whereas HUXt
requires all 128 bins. Full coverage is reconstructed under the assumption
that solar-wind structure corotates rigidly with the
Sun~\cite{owens2026backmapping}; the four candidate reconstructions are
compared after Step~5.

\paragraph{Step 3: undo the acceleration.}
Continued acceleration between $21.5~R_\odot$ and 1~AU is accounted for via
the empirical profile~\cite{riley2011acceleration}
\begin{equation}
V(r) = V_0 \left[ 1 + \alpha \left(1 - \exp\left(-\frac{r - r_0}{r_H}\right)\right) \right],
\label{eq:huxt_accel}
\end{equation}
with $V_0$ the speed at $r_0 = 21.5~R_\odot$, $\alpha = 0.15$, and
$r_H = 50~R_\odot$. Inverting at $r_{1\,\text{AU}} = 215~R_\odot$ gives
\begin{equation}
V_0 = \frac{V_{1\,\text{AU}}}
{1 + \alpha \left[1 - \exp\left(-\frac{r_{1\,\text{AU}} - r_0}{r_H}\right)\right]},
\label{eq:backmap_invert}
\end{equation}
a $\sim$13\% reduction; without it, boundary speeds would be systematically
overestimated~\cite{owens2026backmapping}.

\paragraph{Step 4: correct for solar rotation.}
The Sun rotates during the parcel's transit. The transit time from the inner
boundary to Earth,
\begin{equation}
\tau = \int_{21.5\,R_\odot}^{215\,R_\odot} \frac{dr}{V(r)},
\label{eq:transit_time}
\end{equation}
yields the longitudinal shift
\begin{equation}
\phi_{21.5} = \phi_{1\,\text{AU}} + 2\pi \frac{\tau}{T_{\text{syn}}},
\label{eq:rotation_corr}
\end{equation}
with $T_{\text{syn}} \approx 27.27$~days~\cite{owens2026backmapping}.
Evaluated with Eq.~(\ref{eq:huxt_accel}), $\tau$ depends on the
boundary speed $V_0$: it is $2.0$~days for $V_0 = 700$~km~s$^{-1}$ and
$5.6$~days for $V_0 = 250$~km~s$^{-1}$ (803 and 287~km~s$^{-1}$ at 1~AU,
respectively); slower parcels take longer, reaching $\tau = 7.0$~days at
$V_0 = 200$~km~s$^{-1}$. Because parcels from different 1~AU longitudes can
map to similar boundary longitudes, the mapped speeds are linearly
interpolated onto the uniform 128-bin grid.

\paragraph{Step 5: correct for stream interactions.}
A one-dimensional CNN trained on synthetic HelioMAS pairs of true and
ballistically-backmapped profiles removes the systematic error introduced by
neglecting non-linear stream interactions (fast wind overtaking slow wind),
reducing the mean absolute error at the inner boundary by 49\%, from 18.7 to
$9.5$~km~s$^{-1}$~\cite{owens2026backmapping}.

\paragraph{Longitudinal-coverage variants.}
Four corotation-based reconstructions address the coverage problem, in
increasing order of sophistication. To quantify their trade-off, we
propagated each directly through forward HUXt (no neural network) and
compared with ICME-free daily-mean OMNI on the out-of-sample SC25 benchmark.
These are reconstruction scores, not forecasts and not independent
near-Sun validation: each profile embeds observations around its nominal
date and is evaluated against the same OMNI record from which it was
derived.
\begin{itemize}
    \item \textbf{Corotation backward (\texttt{V\_back}):} fill each longitude
    with its most recent past observation. This is the only variant usable
    for forecasting, and even it carries an information delay of one transit
    time (Section~\ref{sec:methods:bases}). Direct propagation gives an RMSE
    of $32.6$~km~s$^{-1}$ (CC~$0.928$) as a reconstruction.
    \item \textbf{Corotation forward:} fill each longitude with its next
    future observation. The map is identical to corotation backward but
    shifted by one rotation (27.27~days), and cannot be used for real-time
    forecasting.
    \item \textbf{Time-weighted average (\texttt{V\_both}):} blend the forward
    and backward maps with time weighting. This removes the 27.27-day
    discontinuities and gives a marginally lower reconstruction error (RMSE
    $32.4$~km~s$^{-1}$, CC~$0.925$), but it smears sharp features and embeds
    observations up to one rotation ahead of each
    date~\cite{owens2026backmapping}.
    \item \textbf{Dynamic time warping:} match discrete structures between
    consecutive rotations rather than pointwise longitudes, reducing the
    smearing; likewise requires observations before and after the interval
    of interest.
\end{itemize}
This study uses only the corotation-back field. The time-weighted average
and dynamic time warping embed observations up to one Carrington rotation
($\approx$27.27~days) into the future and would leak future information into
the forecast, so they are excluded. Even the corotation-back profile carries
an intrinsic delay: a profile labelled day $d$ embeds observations taken up
to $d+\tau$, because the observation feeding each longitude is mapped back
by its transit time. The causal offsets of Section~\ref{sec:methods:bases}
account for this delay explicitly.

\subsection{Forward HUXt propagation}
\label{sec:methods:forward}
The predicted boundary drives forward HUXt propagation to 1~AU. For each
target date $t$, the predicted 128-bin profile is held constant at the inner
boundary over a five-day window centred on $t$, HUXt is advanced to
$240~R_\odot$, and the observer series at Earth is sampled at day $t$.
Because the boundary is time-independent within the window, the extracted
value is the equilibrium response of the radial solution: the
predicted speed at the Earth-facing longitude, rescaled by the empirical
acceleration ($\times 1.146$ between $21.5~R_\odot$ and 1~AU) and mildly
smoothed by stream interactions. It is not a simulation of the ballistic
transit, and it does not represent day-scale arrival-time jitter;
Section~\ref{sec:disc:limitations} returns to this point. Two controls verify
the protocol: extending the window from 5 to 10~days changes the extracted
series by less than $0.1$~km~s$^{-1}$ on every test day, and flat
($400$~km~s$^{-1}$) or climatological boundaries return their corresponding
equilibrium values, clearly separated from the model series
(Section~\ref{sec:results:horizon}).

\subsection{Dataset construction and temporal splitting}
\label{sec:methods:dataset}
\begin{figure}[h]
  \centering
  \includegraphics[width=\textwidth]{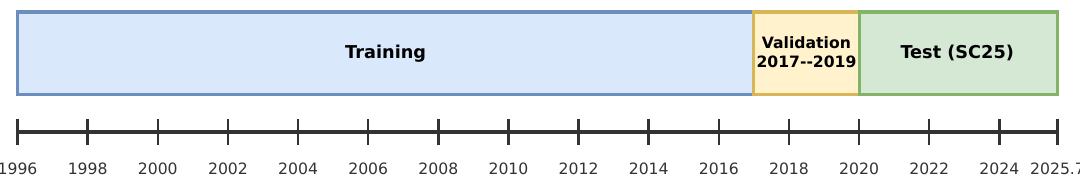}
  \caption{Chronological dataset partitioning and causal sampling scheme.
           Training: pre-2020; validation: 2017--2019; test: SC25 era
           (2020--2025). For any target date $t$, the input window ends at
           $t-(\Delta+1)$ with $\Delta = \text{lead}+7$
           (Section~\ref{sec:methods:bases}), ensuring that no observation
           made after the forecast issue time enters the predictors.}
  \label{fig:split}
\end{figure}

Each supervised sample pairs a strictly past input window of $N$ daily
corotation-back profiles ending at $t-(\Delta+1)$ with the target
128-longitude profile $V_{21.5}(t)$. All fields derive from ICME-free,
inverse-backmapped OMNI data
(Sections~\ref{sec:methods:omni}--\ref{sec:methods:backmapping}), yielding
10,822 valid samples over 1996--2025. The record is partitioned
chronologically (Figure~\ref{fig:split}): training on the pre-2020 era,
validation on its final 12\% (2017--2019), and an unseen test set on the
SC25 era (2020--2025). For 1~AU evaluation, predicted boundaries are
propagated with forward HUXt (Section~\ref{sec:methods:forward}) and compared
against daily-mean OMNI.

Three safeguards prevent leakage. Target normalisation and all
hyperparameter selection use only the training and validation eras. The
causal offsets of Section~\ref{sec:methods:bases} keep every input
observation before the forecast issue time. Input windows may reach back
across a split boundary into earlier history---this is legitimate, since
those observations existed at issue time---but no target or observation from
after the issue time ever enters an input.

\subsection{The SW-CAST architecture and training}
\label{sec:methods:nn_training}
\begin{figure}[t]
\centering
\includegraphics[width=0.95\textwidth]{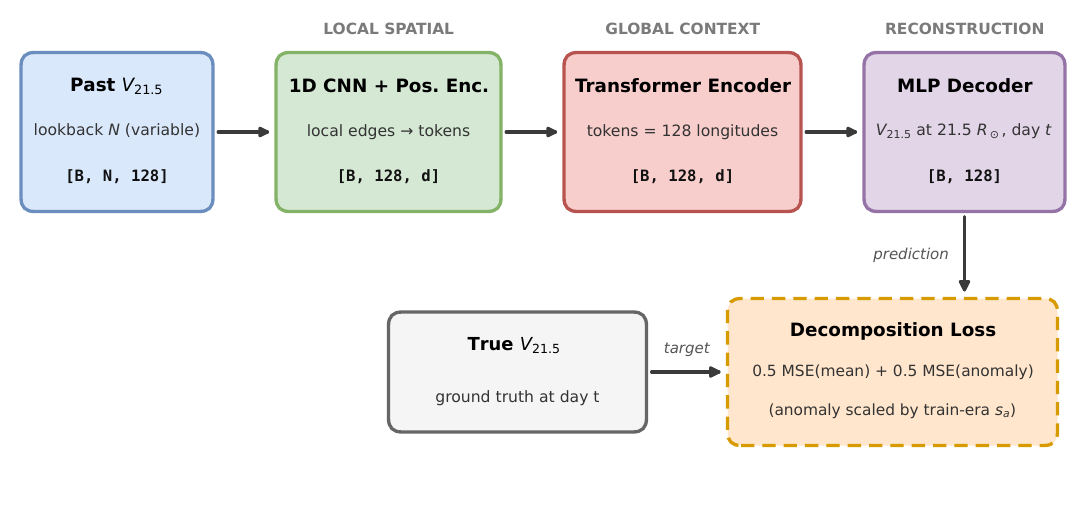}
\caption{The SW-CAST architecture ($\sim$865K parameters) and training
supervision, left to right. Forward pass (top): a lookback window
$\mathbf{V}_{\text{in}}\in\mathbb{R}^{B\times N\times128}$ ($B$ batch, $N=27$
days, 128 longitudes) passes a local spatial stage (1D CNN over the $N$-day
stack, channels $N\to64\to128$, plus learned positional encodings) that forms
$d=128$ longitude tokens; a global context stage (4-layer Transformer,
8~heads, FF~512, pre-norm, GELU) attends across all tokens; and a
reconstruction stage (zero-init MLP decoder, LayerNorm $128\to64\to1$)
directly emits the target-day profile $\hat{V}_{21.5}(t)$ ($[B,128]$).
Supervision (bottom): the prediction and the true boundary at day $t$ are
regressed with the mean/anomaly decomposition loss (Eq.~\ref{eq:loss}); only
observations up to the forecast issue time enter the network.}
\label{fig:nn}
\end{figure}

SW-CAST is a compact neural forecaster ($\sim$865K free parameters, small by
modern standards) based on the Transformer architecture. Its task is simple
to state: given the $21.5~R_\odot$ boundary speed profile observed on each of
the $N$ preceding days --- a stack
$\mathbf{V}_{\text{in}} \in \mathbb{R}^{N \times 128}$ with $N=27$ days (one
synoptic rotation) operationally and 128 Carrington longitudes --- predict
the profile on the target day. The physical premise is that the boundary
profile is organised by long-lived structures: coronal holes that emit
recurrent fast streams, and compression regions where fast wind overtakes
slow wind. The architecture is designed so that each stage mirrors one of
these ingredients (Figure~\ref{fig:nn}).

The first, ``local spatial stage'', slides a small pattern detector (a 1D
convolution with kernel~3) along longitude through the 27-day stack. Like a
matched filter, it responds to local features of the time--longitude map ---
sharp stream boundaries, the rising edge of a high-speed stream, persistent
slow-wind belts --- regardless of where on the Sun they occur. Two such
convolutions (channels $N \to 64 \to 128$, each followed by BatchNorm and
ReLU) build progressively richer local features. Each of the 128 longitudes
is then summarised by a 128-dimensional feature vector (a token), to
which a learned positional encoding is added so that the model knows
where on the Sun each token sits.

The second, ``global context stage'', lets every longitude exchange
information with every other longitude. This is the role of
self-attention: each token is compared with all others, and the model
learns which longitudes are informative for which --- for example, that the
fast stream at one longitude tends to reappear $\sim$27~days later at the
corotated position, or that a fast stream trailing a slow one implies a
compression front between them. Four pre-norm Transformer layers (8 attention
heads, $d_{\text{model}}=128$, feedforward width~512, GELU) refine each token
with this global context.

The third, ``reconstruction stage'', converts each refined token back into
a single speed value through a small per-longitude decoder (LayerNorm,
$128 \to 64 \to 1$). Its final layer is initialised to zero, so the untrained
model starts from a flat (climatology-like) prediction and learns only the
departures from it --- a standard technique that stabilises early training.

Supervision compares the predicted profile with the true boundary of the
same day (lower row of Figure~\ref{fig:nn}). The network never sees ground
truth later than the output profile; together with the causal input offsets
of Section~\ref{sec:methods:bases}, this enforces strict causality.

Headline configurations are trained with three seeds (42/43/44) and reported
as mean $\pm$ standard deviation; ablation grids use seed~42. Each checkpoint
is evaluated on the SC25 test set; application to the 1996--2019 era is
retrospective and labelled in-sample wherever reported. At inference each
configuration uses a single, non-ensembled model, and the resulting
$21.5~R_\odot$ profiles are propagated to 1~AU with HUXt.

The training objective reflects the two ways a forecast can be wrong: it can
miss the overall speed level of a profile, or it can miss the longitudinal
structure (the placement and amplitude of fast and slow streams). We
therefore split the loss into a bulk-mean term and a structure term.
Profiles are z-scored by the training-target mean and
standard deviation ($\mu = 362.0$~km~s$^{-1}$, $\sigma = 82.2$~km~s$^{-1}$),
and
\begin{equation}
\mathcal{L} = 0.5\,\mathrm{MSE}\!\left(\bar{\hat{v}}_z, \bar{v}_z\right)
+ 0.5\, s_a^{-2}\,\mathrm{MSE}\!\left(\hat{\mathbf{v}} - \bar{\hat{v}},\, \mathbf{v} - \bar{v}\right),
\label{eq:loss}
\end{equation}
where bars denote per-profile longitudinal means, subscript $z$ denotes the
z-scored profile mean, and $s_a = 71.5$~km~s$^{-1}$ is the pooled RMS anomaly
of the training targets (training era only). The first term penalises errors
in the mean speed of each profile; the second, made dimensionless by $s_a$,
penalises errors in the anomaly pattern --- the stream structure relative to
that mean. Both terms therefore have comparable weight, and neither aspect
can be sacrificed for the other. At convergence the terms contribute
$\approx 0.002$ and $\approx 0.29$ to the total loss ($\approx 0.31$): the
mean speed is learned quickly, and most of the training effort goes into
reproducing the stream structure.

\subsection{Experimental setup and ablation study}
\label{sec:methods:bases}
We evaluate a grid of configurations organized into four experimental tracks.
All configurations share the same network architecture
(Section~\ref{sec:methods:nn_training}) and training protocol
(Section~\ref{sec:methods:dataset}); they differ in three primary design
choices: the causal deployment offset, the input history length, and the
forecast horizon.

\paragraph{Causal offset rule.}
A $V_{\text{back}}$ profile assigned to day $d$ incorporates in-situ
observations up to day $d+\tau$, where $\tau$ is the ballistic transit time
(Eq.~\ref{eq:transit_time}). This transit time ranges nominally from $2.0$ to
$5.6$~days, extending up to $7.0$~days for the slowest solar wind parcels in
the record. For a forecast targeting day $t$ and issued at
$t - T_{\text{lead}}$, accounting for a 1-day OMNI processing latency
($t_{\text{latency}}$) and a 1-day safety margin ($t_{\text{margin}}$), the
most recent usable input profile $L$ must satisfy the strict causality
condition:
\begin{equation}
L + \tau_{\max} + t_{\text{latency}} + t_{\text{margin}} \;\le\; t - T_{\text{lead}}
\quad\Longrightarrow\quad
\Delta \;=\; T_{\text{lead}} + \lceil\tau_{\max}\rceil + 1 + 1 - 1
\;=\; T_{\text{lead}} + 7,
\label{eq:offset_rule}
\end{equation}
where $\Delta = t - L$ is the deployment offset and we assume the nominal
bound $\tau_{\max}=5.6$~days. Consequently, the most recent input profile is
$t-(T_{\text{lead}}+8)$, which embeds observations up to
$t-(T_{\text{lead}}+2.4)$, yielding a $0.4$-day causal slack at the nominal
bound. While slower parcels reduce this slack, they do not violate causality.
Empirical verification confirms that the slowest parcel embedded in any Solar
Cycle~25 input profile has a transit time of $\tau = 7.0$~days
($V_0 = 200$~km~s$^{-1}$). This exactly satisfies the 1-day latency requirement
(leaving $0.00$~days of slack), ensuring that no test day inadvertently
incorporates post-issue observations.

Table~\ref{tab:offsets} summarizes the deployment offsets for the evaluated
lead times. Employing a smaller offset, such as $\Delta=T_{\text{lead}}+1$,
would permit the inclusion of observations made up to $\sim 1.4$~days prior
to the target day---effectively introducing data leakage from the future. As
demonstrated in Section~\ref{sec:results:horizon}, such a non-causal offset
artificially improves boundary prediction skill by $\approx 5$~km~s$^{-1}$ in
RMSE, while altering the 1~AU skill by less than $1$~km~s$^{-1}$.

\begin{table}[t]
\centering
\caption{Causal deployment offsets (Eq.~\ref{eq:offset_rule}) for the
corotation-backmapped branch. ``Freshest label'' denotes the most recent
input profile; ``Latest embedded obs.'' is the most recent observation time
it can contain at the nominal bound ($\tau_{\max}=5.6$~d); the strict
requirement is $\le t-T_{\text{lead}}-2$ (1~d latency + 1~d margin).
Worst-case slow parcels ($\tau=7.0$~d) consume the margin but remain strictly
causal (see text).}
\label{tab:offsets}
\begin{tabular}{ccccc}
\toprule
Lead $T_{\text{lead}}$ (d) & Offset \(\Delta\) & Freshest label & Latest embedded obs. & Causal slack (d) \\
\midrule
5  & 12 & \(t-13\) & \(t-7.4\)  & 0.4 \\
7  & 14 & \(t-15\) & \(t-9.4\)  & 0.4 \\
14 & 21 & \(t-22\) & \(t-16.4\) & 0.4 \\
27 & 34 & \(t-35\) & \(t-29.4\) & 0.4 \\
\bottomrule
\end{tabular}
\end{table}

\paragraph{Operational base model.}
The primary operational configuration utilizes a 27-day history of the
corotation-backmapped field, applying the strictly causal 5-day lead offset
($\Delta=12$):
\begin{equation}
\mathbf{V}_{\text{in}}(t) = \left[ V_{\text{back}}(t{-}39), \, \ldots, \,
V_{\text{back}}(t{-}13) \right] \in \mathbb{R}^{27 \times 128}.
\label{eq:vback_input}
\end{equation}
It is trained using three independent random seeds and evaluated both at the
inner boundary ($21.5~R_\odot$) and at 1~AU following forward propagation.

\paragraph{Ablation of input history length.}
To isolate the contribution of temporal context, we conduct an ablation study
varying the input history length $N \in \{3, 7, 14, 27\}$ days, while keeping
all other hyperparameters fixed. Evaluation is performed at $21.5~R_\odot$.
To ensure a controlled comparison across different history lengths, all
configurations in this ablation share a common retrospective offset; thus,
the results isolate the effect of temporal context independent of causal
masking constraints.

\paragraph{Forecast horizon scaling.}
To assess the model's predictive capability over extended periods,
single-branch models are trained for strictly causal forecasts at lead times
of 5, 7, 14, and 27~days. The corresponding causal offsets
($\Delta = 12, 14, 21, 34$; Table~\ref{tab:offsets}) are applied, with a fixed
history length of $N=27$. The 5- and 7-day models, representing the primary
operational use cases, are trained with three seeds to quantify variance; the
14- and 27-day models, which probe the recurrence limit of the corotation
assumption, are trained with a single seed (42) due to computational
constraints.

\subsection{Evaluation metrics}
\label{sec:metrics}
Forecast errors are reported in km~s$^{-1}$. For $M$ predicted--observed pairs
$(\hat{v}_i, v_i)$, the root-mean-square error (RMSE) and mean absolute error
(MAE) are defined as:
\begin{equation}
\mathrm{RMSE} = \sqrt{\frac{1}{M}\sum_{i=1}^{M} (\hat{v}_i - v_i)^2}, \qquad
\mathrm{MAE} = \frac{1}{M}\sum_{i=1}^{M} |\hat{v}_i - v_i|.
\label{eq:metrics_error}
\end{equation}
The calculation of the Pearson correlation coefficient (CC) differs between
the two verification domains due to their dimensionalities. At the
inner boundary, CC is computed as the mean over all test days of the
per-profile Pearson correlation between the predicted and true 128-longitude
profiles:
\begin{equation}
\mathrm{CC} = \frac{1}{M}\sum_{j=1}^{M}
\frac{\sum_l (\hat{v}_{jl} - \bar{\hat{v}}_j)(v_{jl} - \bar{v}_j)}
{\sqrt{\sum_l (\hat{v}_{jl} - \bar{\hat{v}}_j)^2}\,
\sqrt{\sum_l (v_{jl} - \bar{v}_j)^2}},
\label{eq:metrics_cc}
\end{equation}
where $l$ indexes longitude and overbars denote profile means. At 1~AU,
the forecast yields a single scalar value per day, rendering a per-sample
spatial correlation undefined. Therefore, the 1~AU CC denotes the pooled
Pearson correlation computed over all $M$ test days. This convention is
applied identically across all models and reference calculations. All 1~AU
metrics, including the propagation ceiling, use the daily-mean OMNI target
(Section~\ref{sec:methods:omni}).

% ======================================================================

\section{Results}
\label{sec:results}

The results are organized according to the four experimental configurations
outlined in Section~\ref{sec:methods:bases}. First, we evaluate the strictly
causal base model against the propagation-limited ceiling defined by the
inverse-plus-forward HUXt pipeline itself. Second, we present ablations
on history length and forecast horizon, including the cost of strict
causality. Third, we examine qualitative examples and the May 2024 superstorm.
Finally, we compare our results with the published solar-wind forecast models
of other authors. All headline numbers come
from the out-of-sample Solar Cycle~25 test set (2070~days) against daily-mean
OMNI.

\subsection{Experiment 1: The strictly causal base model against the propagation ceiling}
\label{sec:results:base}

We first ask whether inverse-backmapped solar-wind observations alone can
produce a strictly causal 1~AU forecast, that is, one issued using no
information from after the forecast issue time. The honest offset rule
(Eq.~\ref{eq:offset_rule}) makes this precise: at a 5-day lead the freshest
input profile is \(t-13\), and no observation made after \(t-7.4\) enters the
network.

On the out-of-sample SC25 test set, SW-CAST-5 (offset 12, \(N=27\)) achieves a
\(21.5~R_\odot\) RMSE of \(62.9 \pm 0.6\)~km~s\(^{-1}\) with a CC of
\(0.376 \pm 0.003\), and, after forward HUXt propagation to 1~AU, an RMSE of
\(76.6 \pm 0.7\)~km~s\(^{-1}\) with a CC of \(0.447 \pm 0.002\) and an MAE of
\(58.9\)~km~s\(^{-1}\) (three seeds).

Table~\ref{tab:baselines} places these numbers against the best forecast this
framework could in principle deliver. That limit is imposed not by the
network but by the propagation step itself: driving forward HUXt with the
true inverse-backmapped boundary---reconstructed from real OMNI
observations with zero forecast error---yields a
1~AU RMSE of \(32.6\)~km~s\(^{-1}\) and CC of \(0.928\) (and \(32.4\)~km~s\(^{-1}\),
CC \(0.925\) for the time-weighted \(V_{\text{both}}\) reconstruction).
SW-CAST-5 therefore trails that oracle reconstruction by
\(44.0\)~km~s\(^{-1}\) in RMSE and \(0.481\) in CC (\(76.6\) vs \(32.6\)~km~s\(^{-1}\);
\(0.447\) vs \(0.928\)).

\begin{table}[t]
\centering
\caption{Strictly causal 5-day-lead forecast versus the propagation-limited
ceiling at 1~AU on the out-of-sample SC25 test set ($N=2070$), all against
the ICME-free daily-mean OMNI target. The ceiling rows propagate the
true inverse-backmapped boundary through forward HUXt with no
network---that is, with no forecast error: being reconstructions that embed
observations around their nominal date, they upper-bound the skill of any
forecast at any lead. ``Info cutoff'' is the latest observation a forecast
may use. Network values are mean $\pm$ std over three seeds.}
\label{tab:baselines}
\begin{tabular}{lc ccc}
\toprule
Forecast & Info cutoff & RMSE & MAE & CC \\
\midrule
\textbf{SW-CAST-5} & obs $\le t-7.4$ & $\mathbf{76.6 \pm 0.7}$ & 58.9 & $\mathbf{0.447 \pm 0.002}$ \\
ceiling: \texttt{V\_back} (true boundary) & reconstruction & 32.6 & 22.6 & 0.928 \\
ceiling: time-weighted (\texttt{V\_both}) & reconstruction & 32.4 & 23.9 & 0.925 \\
\bottomrule
\end{tabular}
\end{table}

These findings lead to two conclusions. First, inverse-backmapped solar-wind
observations alone can produce a strictly causal 1~AU forecast, albeit one that
still trails the reconstruction-only ceiling by \(44.0\)~km~s\(^{-1}\) in RMSE.
Second, the single corotation-back branch is both the
simplest and an accurate operational configuration. We therefore adopt the
\(V_{\text{back}}\) branch in the experiments that follow.

\subsection{Experiments 2--3: History, horizon, and the price of causality}
\label{sec:results:horizon}
\label{sec:results:depth}

We investigate three questions regarding the single \(V_{\text{back}}\)
branch. How much past context does the model require? What forecast horizon
can it achieve? And what does strict causality itself cost?

\begin{figure}[t]
\centering
\includegraphics[width=0.99\textwidth]{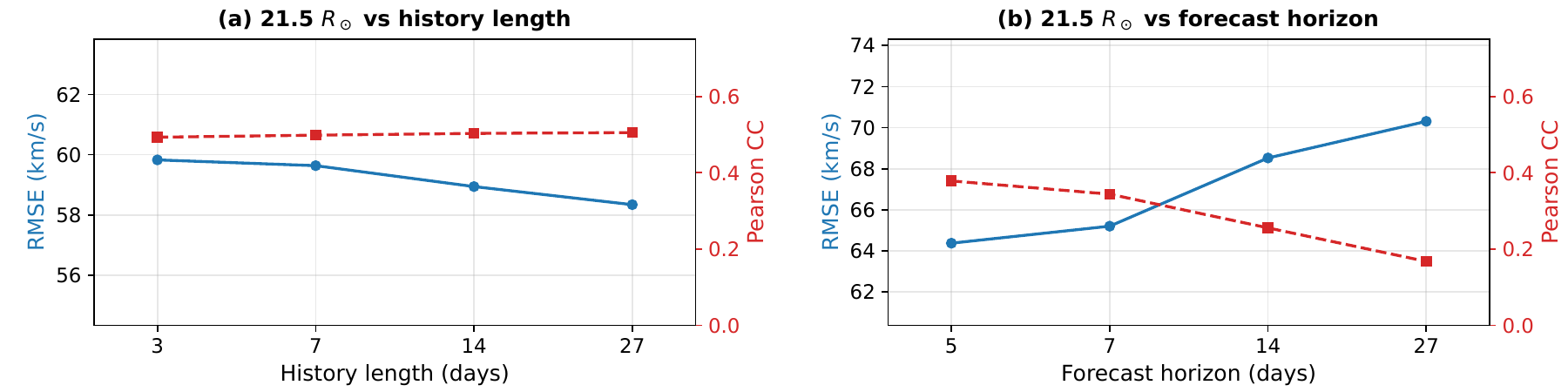}
\caption{Skill of the single \(V_{\text{back}}\) branch on the out-of-sample SC25 test set. (a) \(21.5~R_\odot\) RMSE (solid) and Pearson CC (dashed) versus input history length \(N \in \{3, 7, 14, 27\}\) days at a common offset (relative ablation, Experiment~2). (b) The same metrics versus forecast horizon for leads 5, 7, 14, and 27~days at the strictly causal offsets \(\Delta = \text{lead}+7\), \(N=27\) (Experiment~3).}
\label{fig:horizon}
\end{figure}

\paragraph{History length.} In the depth ablation (Experiment~2, common offset
across depths), the model benefits from longer context up to about one
Carrington rotation: expanding the input window from \(N=3\) to \(N=27\) days
leaves the \(21.5~R_\odot\) RMSE essentially flat
(\(58.0\), \(57.6\), \(58.5\), and \(58.0\)~km~s\(^{-1}\) for
\(N=3, 7, 14, 27\); CC \(0.49\)--\(0.50\); Figure~\ref{fig:horizon}a).
The recent corotation-back profiles carry most of the predictive signal at
this radius. We nevertheless retain \(N=27\) for the operational model, for
consistency with the canonical configuration; the choice costs less than
\(0.9\)~km~s\(^{-1}\) relative to any depth.

\paragraph{Forecast horizon.} Figure~\ref{fig:horizon}b and
Table~\ref{tab:horizon} show the honest horizon curve. At the boundary,
skill degrades monotonically: the RMSE rises from \(62.6\)~km~s\(^{-1}\) at
lead~5 to \(69.0\)~km~s\(^{-1}\) at lead~27, and the CC falls from \(0.379\)
to \(0.168\). At 1~AU, leads 5 and 7 are statistically indistinguishable
(paired difference \(-0.3 \pm 0.2\)~km~s\(^{-1}\) in RMSE and \(-0.003\) in
CC over three seeds; all differences below 0.7~km~s\(^{-1}\)), and a
single-seed run at lead~14 (\(76.7\)~km~s\(^{-1}\)) lies within the same seed
scatter (\(\pm 0.7\)~km~s\(^{-1}\)); all three leads remain about
\(44\)~km~s\(^{-1}\) above the propagation ceiling of
\(32.6\)~km~s\(^{-1}\) (Table~\ref{tab:baselines}). At lead~27 the RMSE rises
to \(80.5\)~km~s\(^{-1}\), about \(48\)~km~s\(^{-1}\) above the ceiling, and
the correlation falls to \(0.335\), far below the ceiling value of \(0.928\);
the CC gap is much larger than the observed seed noise (\(\pm 0.002\)). We
therefore limit operational claims to leads of 14 days or less.

\begin{table}[t]
\centering
\caption{Strictly causal horizon curve (offsets \(\Delta=\text{lead}+7\),
\(N=27\)) on the out-of-sample SC25 test set at 1~AU (ICME-free daily-mean
OMNI). Leads 5 and 7: mean over three seeds; leads 14 and 27: seed 42. For
reference, propagating the true inverse-backmapped boundary through
forward HUXt (no network, no forecast error) gives a 1~AU RMSE of
\(32.6\)~km~s\(^{-1}\) (CC \(0.928\))---the propagation-limited ceiling,
identical at every lead since it carries no forecast error.}
\label{tab:horizon}
\begin{tabular}{ccc}
\toprule
Lead (d) & \(21.5~R_\odot\) RMSE / CC & 1~AU RMSE / CC \\
\midrule
5  & \(62.9 \pm 0.6\) / \(0.376\) & \(76.6 \pm 0.7\) / \(0.447\) \\
7  & \(63.7 \pm 0.4\) / \(0.343\) & \(76.3 \pm 0.5\) / \(0.443\) \\
14 & 66.7 / 0.255 & 76.7 / 0.429 \\
27 & 69.0 / 0.168 & 80.5 / 0.335 \\
\bottomrule
\end{tabular}
\end{table}

\paragraph{Why boundary degradation attenuates at 1~AU.} From lead 5 to
lead 27 the boundary CC falls by a factor of \(2.24\) (\(0.376 \to 0.168\)),
while the 1~AU CC falls by only a factor of \(1.33\) (\(0.447 \to 0.335\)).
Two properties of the propagation protocol explain the attenuation
(Section~\ref{sec:methods:forward}). First, the extracted Earth series samples
the single longitude with zero corotation lag---the best-observed part of each
input map---whereas the boundary metrics average all 128 longitudes, including
the poorly constrained far-side ones. Second, the tiled-boundary propagation
returns the equilibrium, accelerated and smoothed response to each profile,
which compresses amplitude differences between configurations. The same
propagation protocol was verified explicitly at $21.5~R_\odot$ with flat and
climatological control boundaries (uncorrelated with the model series) and
with a 10-day window extension ($<0.1$~km~s\(^{-1}\) change on all test days).

\begin{figure}[t]
\centering
\includegraphics[width=0.99\textwidth]{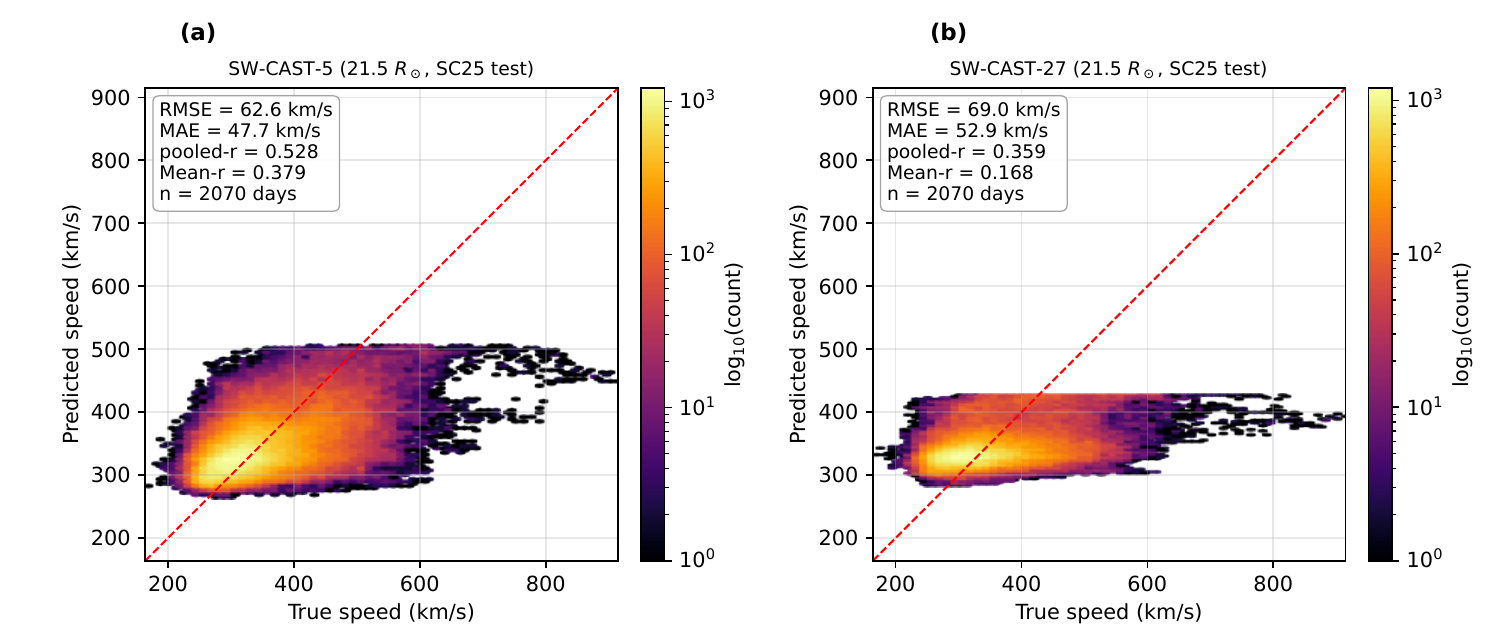}
\caption{True versus predicted \(21.5~R_\odot\) speed on the out-of-sample SC25 test set for (a) SW-CAST-5 ($N=27$, offset 12) and (b) SW-CAST-27 ($N=27$, offset 34). The red dashed line marks perfect prediction. Each panel reports RMSE, MAE, the pooled Pearson correlation of all predicted--observed pairs (pooled-r), and the mean per-sample correlation (Mean-r; the CC of Eq.~\ref{eq:metrics_cc}) over 2070 test days. Points are rasterized; axes, labels, text, and the 1:1 line are vector.}
\label{fig:scatter}
\end{figure}

Figure~\ref{fig:scatter} shows how the forecast fails at long lead. At
lead~5, predictions cluster near the 1:1 line across the full speed range,
including the fast-wind tail (MAE \(47.7\)~km~s\(^{-1}\) at the boundary). At
lead~27, the cloud widens and tilts away from the line: the model underpredicts
true fast streams and overpredicts slow wind (MAE \(52.9\)~km~s\(^{-1}\)).

This tilt marks regression to the mean. Coronal-hole streams have sharp edges,
and their imprint in the corotation-back input lasts about a rotation. Within
that window, the model can still place the peaks correctly. After that window,
the input no longer constrains the stream shape, so the network returns to the
smooth background. Fast peaks flatten, slow minima fill in, and the forecast
approaches climatology. This pattern explains why the long-lead 1~AU windows in
Section~\ref{sec:results:qualitative} lose the fast-stream peaks first, and
why the lead-27 forecast departs from the propagation ceiling far more in
correlation than in RMSE.

\subsection{Qualitative analysis: boundary profiles and 1~AU windows}
\label{sec:results:qualitative}

\begin{figure}[t]
\centering
\includegraphics[width=0.99\textwidth]{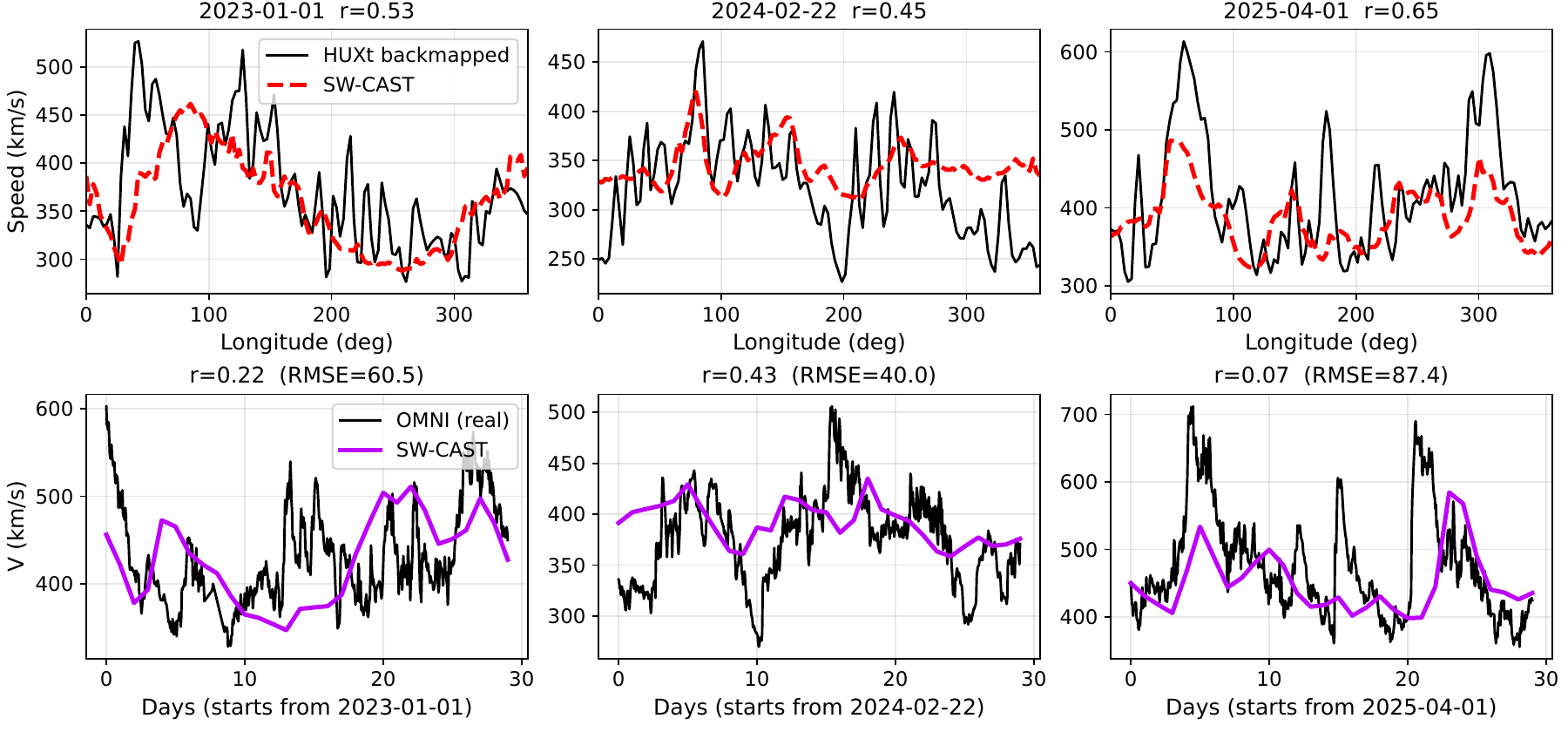}
\caption{SW-CAST at \(21.5~R_\odot\) (top) and 1~AU (bottom) for three 30-day SC25 windows starting on 2023-01-01, 2024-02-22, and 2025-04-01. Top row: true inverse-HUXt backmapped boundary (black solid) vs.\ SW-CAST prediction (red dashed); panel titles show the date and per-profile Pearson correlation. Bottom row: raw hourly OMNI (black) vs.\ HUXt-propagated SW-CAST (purple); panel titles show the per-window Pearson correlation and RMSE (km/s).}
\label{fig:qualitative}
\end{figure}

To complement the aggregated metrics, Figure~\ref{fig:qualitative} inspects
representative examples of the predicted boundaries and their
HUXt-propagated 1~AU counterparts on the out-of-sample SC25 test set, for the
strictly causal SW-CAST-5 model (offset 12, \(N=27\)). Three 30-day windows
are shown, starting on 2023-01-01, 2024-02-22, and 2025-04-01. In the top
row, the predicted \(21.5~R_\odot\) profile (red dashed) reproduces the
large-scale stream structure of the true inverse-backmapped boundary (black
solid), including the amplitudes and positions of the high-speed peaks
(per-profile correlations \(0.53\), \(0.45\), and \(0.65\)). The bottom row
translates these boundaries into 1~AU forecasts: raw hourly OMNI (black)
against the HUXt-propagated SW-CAST series (purple), with per-window
correlations \(0.22\), \(0.43\), and \(0.07\) (RMSE \(60.5\), \(40.0\), and
\(87.4\)~km~s\(^{-1}\)). This spread across windows is consistent with the
pooled horizon metrics of Section~\ref{sec:results:horizon} and with the
regression-to-the-mean behaviour quantified there.

\subsection{Case study: the May 2024 superstorm}
\label{sec:results:superstorm}

\begin{figure}[t]
\centering
\includegraphics[width=0.99\textwidth]{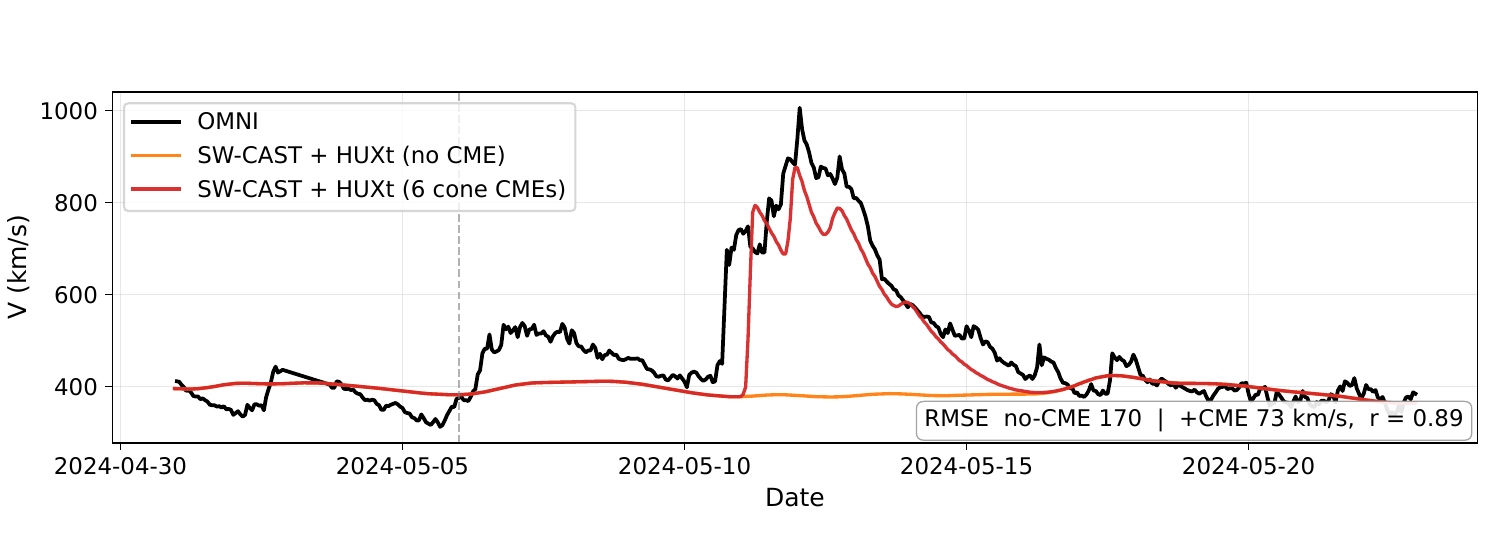}
\caption{May 2024 superstorm at 1~AU: raw ICME-intact OMNI speed (black) vs.\ forward HUXt propagation of the SW-CAST-5 \(21.5~R_\odot\) boundary without CMEs (orange) and with the six cone CMEs of Table~\ref{tab:may2024_cmes} inserted at the inner boundary (red). The flat corotation-back boundary misses the storm entirely (correlation \(=-0.308\)), while the six-CME run reproduces the surge (model peak \(876.1\)~km~s\(^{-1}\) at 2024-05-11 23:00~UT; RMSE \(73.3\)~km~s\(^{-1}\), correlation \(=0.890\) over May 2024).}
\label{fig:superstorm}
\end{figure}

The May 2024 superstorm provides a direct test of the framework's ability to combine an ambient-wind forecast with CME propagation. This event was the strongest geomagnetic storm of SC25, driven by active regions 13664 and 13665, and reached G5 with Dst \(\sim -412\)~nT~\cite{yasyukevich_extreme_2025}. A corotation-back forecast cannot capture this event. For the storm week, the SW-CAST-5 boundary is flat and slowly varying (\(\sim\)305--365~km~s\(^{-1}\) at all longitudes). Consequently, a no-CME forward HUXt propagation misses the shock entirely, yielding an RMSE of \(170.4\)~km~s\(^{-1}\) and a correlation of \(-0.308\) against raw ICME-intact OMNI (Fig.~\ref{fig:superstorm}, orange curve).

To include the transient component, we insert the six CMEs from the DONKI/GCS catalogue as cone CMEs at the \(21.5~R_\odot\) inner boundary and propagate them together with the SW-CAST-5 background (Fig.~\ref{fig:superstorm}, red curve). Table~\ref{tab:may2024_cmes} lists the catalogue parameters, transcribed from Thampi et al.~\cite{thampi2025} for the storm of 2024 May 10. For each CME, the catalogue provides the initiation time on the Sun, the nose speed and the time at \(21.5~R_\odot\) from the GCS fit, the HEEQ longitude and latitude of the cone axis, and the angular half-angle. We insert cones at \(21.5~R_\odot\) using the catalogue speed, with the launch epoch taken directly as the catalogue epoch (no transit shift), so that the CME launch height coincides with the HUXt inner boundary. Each cone carries twice the catalogue half-angle as its full angular width.

The six-CME run reproduces the observed storm surge at Earth (Fig.~\ref{fig:superstorm}). The model peak of \(876.1\)~km~s\(^{-1}\) occurs at 2024-05-11 23:00~UT, \(2\)~hours before the OMNI maximum of \(1006\)~km~s\(^{-1}\) at 2024-05-12 01:00~UT, with a \(13\%\) low amplitude. Over the full May 2024 window, the RMSE drops from \(170.4\) to \(73.3\)~km~s\(^{-1}\), and the correlation rises from \(-0.308\) to \(0.890\) relative to raw OMNI. This case study illustrates the pathway discussed in Section~\ref{sec:discussion}: the corotation-back branch supplies a physically consistent ambient boundary, and cone CMEs---once their parameters are specified---are propagated by HUXt to give a combined ambient and transient forecast.

\begin{table}[t]
\centering
\small
\setlength{\tabcolsep}{4pt}
\caption{Cone CME parameters for the May 2024 superstorm used in the forward HUXt run, transcribed verbatim from Table~1 of Thampi et al.~\cite{thampi2025} (DONKI/GCS catalogue) for the Gannon superstorm of 2024 May 10 (Earth-directed CMEs of AR 13664 and 13665). Columns give the CME initiation time on the Sun, the catalogue epoch (GCS fit time at \(21.5\,R_\odot\), used here as the launch epoch at its native height, the inner boundary), nose speed, and HEEQ longitude, latitude, and angular half-angle of the cone axis.}
\label{tab:may2024_cmes}
\begin{tabular}{lcccccc}
\toprule
ID & Initiation (UT) & Catalogue epoch (UT) & \(V_{\text{CME}}\) (km~s\(^{-1}\)) & Lon (\(^{\circ}\)) & Lat (\(^{\circ}\)) & Half-angle (\(^{\circ}\)) \\
\midrule
CME-1 & 2024-05-08 05:36 & 2024-05-08 09:30 & 870  & 9   & \(-7\) & 43 \\
CME-2 & 2024-05-08 12:24 & 2024-05-08 16:58 & 776  & 3   & \(-5\) & 45 \\
CME-3 & 2024-05-08 19:12 & 2024-05-08 23:27 & 828  & \(-23\) & 3  & 38 \\
CME-4 & 2024-05-09 18:23 & 2024-05-09 20:27 & 1236 & 12  & \(-5\) & 45 \\
CME-5 & 2024-05-10 07:12 & 2024-05-10 10:35 & 1018 & 31  & \(-2\) & 41 \\
CME-6 & 2024-05-11 01:36 & 2024-05-11 04:22 & 1263 & 51  & 0    & 51 \\
\bottomrule
\end{tabular}
\end{table}

\subsection{Data extent and cross-cycle generalization}
\label{sec:results:dataextent}

The inverse-backmapped solar wind at $21.5~R_\odot$ is available back to 1996,
spanning three solar cycles (23--25). Because the pipeline requires no
magnetograms or coronal model outputs, the full record is usable. The purely
solar-wind pipeline therefore trains on substantially more data than any
magnetic-field-dependent configuration.

The final base model is trained on the pre-2020 single split (declining
phase of SC23 and all of SC24) and evaluated strictly out-of-sample on SC25.
On the SC25 test set, the corotation-back model achieves a 1~AU RMSE of
$76.6$~km~s$^{-1}$ (correlation $0.45$) at a strictly causal 5-day lead.
These results
indicate that the recurrence-based boundary generalizes robustly across solar
cycles, despite substantial differences in activity level between SC24 and
SC25. The rotation-lookback approach provides a self-calibrating reference
that automatically adapts to the prevailing solar-wind speed distribution.

\subsection{Comparison with previous work and conceptual framework}
\label{sec:results:comparison}

\begin{figure}[t]
\centering
\includegraphics[width=0.99\textwidth]{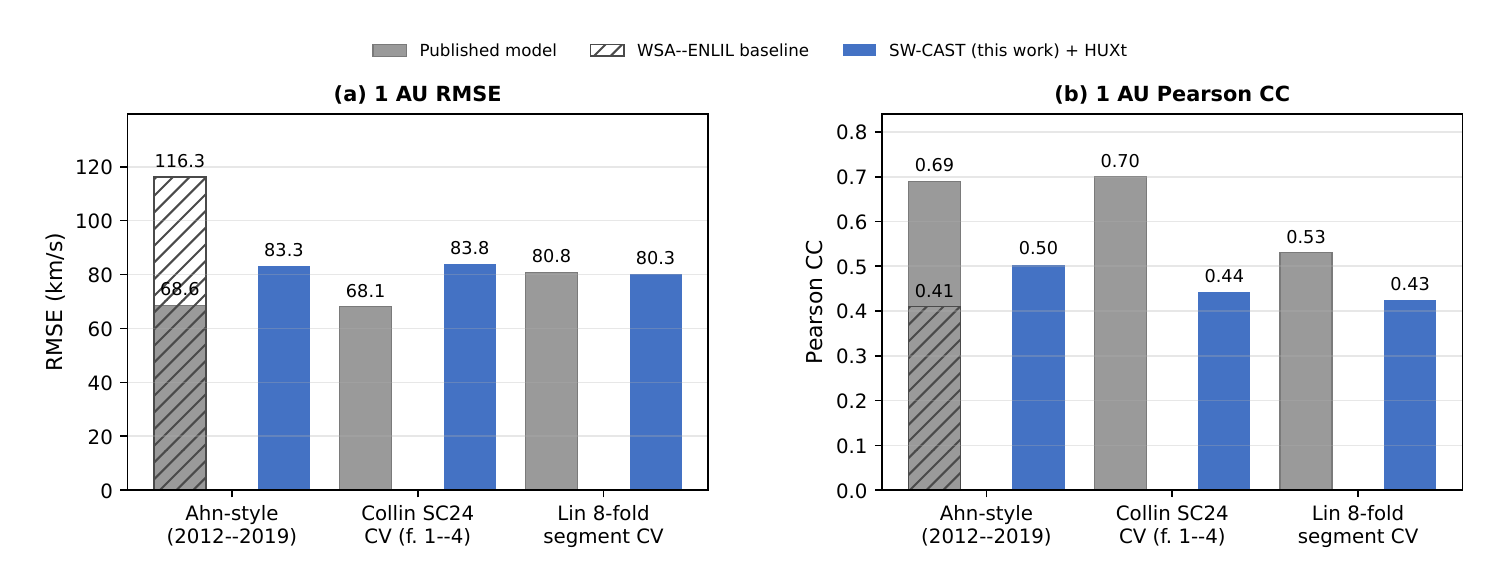}
\caption{1~AU comparison with published solar-wind speed prediction models, grouped by test protocol rather than by model. (a)~RMSE and (b)~Pearson CC for the protocols of Table~\ref{tab:literature}. Hatched bar: physics-based WSA--ENLIL baseline. All this-work bars are the corotation-back branch at 1~AU (SW-CAST-5 \(+\) HUXt) under the respective protocol; our values use daily-mean OMNI verification.}
\label{fig:comparison}
\end{figure}

Table~\ref{tab:literature} and Fig.~\ref{fig:comparison} compare our model with published approaches. This comparison requires careful interpretation. Our model predicts the solar-wind speed profile at the HUXt inner boundary (\(21.5\,R_\odot\)) and then propagates it to 1~AU. In contrast, most published models predict directly at 1~AU. The propagation step rescales the boundary by the acceleration factor (\(\approx 1.15\)) and samples a single longitude per day (Section~\ref{sec:methods:forward}); on the SC25 test set it raises the RMSE from \(62.9\)~km~s\(^{-1}\) at the boundary to \(76.6\)~km~s\(^{-1}\) at 1~AU.

To reduce protocol differences, we evaluated the single corotation-back branch (Section~\ref{sec:results:base}) under approximate versions of published benchmark protocols. These evaluations use the fold-based retrospective split and the retrospective offset convention (\(\Delta=\text{lead}+1\)); the strictly causal offsets shift the 1~AU RMSE by at most \(\sim 1\)~km~s\(^{-1}\) (Section~\ref{sec:results:horizon}), leaving the ordering below unchanged. Under an Ahn-style October--December 2012--2019 protocol, our model reaches \(83.31\)~km~s\(^{-1}\) at 1~AU (CC~\(0.504\)). The published Ahn et al.~\cite{ahn2025} 1~AU RMSE is \(68.6\)~km~s\(^{-1}\) (CC~\(0.69\)). Under a Collin-style SC24 CV protocol, our model reaches \(83.78\)~km~s\(^{-1}\) (CC~\(0.442\)), compared with the published \(68.1\)~km~s\(^{-1}\) (CC~\(0.70\)). Under Lin et al.'s~\cite{lin2024} 8-fold segment-CV protocol, it reaches \(80.34\)~km~s\(^{-1}\) at 1~AU (CC~\(0.425\)), compared with the published \(80.8\)~km~s\(^{-1}\) (CC~\(0.53\)).

These results show that, at a strict multi-day lead and at the \(21.5\,R_\odot\) inner-boundary resolution, our model does not outperform the published data-driven benchmarks: it is behind Ahn et al.\ by \(\approx15\)~km~s\(^{-1}\), behind Collin et al.\ by \(\approx16\)~km~s\(^{-1}\) on the SC24 protocol, essentially on par with Lin et al.\ (\(-0.5\)~km~s\(^{-1}\)), and ahead of the physics-based WSA--ENLIL baseline (\(116.3\)~km~s\(^{-1}\)). Two protocol asymmetries qualify these gaps. First, the comparison mixes forecast horizons: Ahn et al.\ issue forecasts 3~days ahead and Collin et al.\ 4~days ahead, whereas our headline configuration uses a strictly causal 5-day lead. Second, our verification uses daily-mean OMNI, whereas the published values are verified at hourly cadence; daily averaging lowers RMSE, so the quoted gaps are, if anything, lower bounds. The published models also enjoy a nowcasting advantage: they allow recent L1 \(V_{sw}\) as input and do not impose the same inner-boundary reconstruction constraint. Our model intentionally sacrifices short-term statistical accuracy. In return, it produces a physically meaningful \(21.5\,R_\odot\) boundary that can be coupled with physics-based propagation and transient-event insertion.

\begin{table*}[t]
\centering
\caption{Protocol-matched comparison of the corotation-back branch (with forward HUXt propagation to 1~AU) with published solar-wind speed prediction models. Each row group pairs our model and a published model evaluated under the same test protocol; \(\Delta\) is the literature RMSE minus our RMSE (positive values would indicate that our model is more accurate). All values are at 1~AU; our values use daily-mean OMNI, the published values their original (hourly) cadence. Full protocol-independent metrics are shown in Fig.~\ref{fig:comparison}.}
\label{tab:literature}
\small
\begin{tabular}{l l c c r}
\toprule
Protocol (test period) & Model & RMSE (km/s) & CC & \(\Delta\) RMSE\\
\midrule
Ahn-style (Oct--Dec 2012--2019) & \textbf{SW-CAST-5} & 83.31 & 0.504 & --- \\
 & Ahn et al.~\cite{ahn2025} & 68.6 & 0.69 & $-14.7$ \\
 & WSA--ENLIL~\cite{ahn2025} & 116.3 & 0.41 & $+33.0$ \\
\midrule
Collin-style SC24 CV (folds 1--4) & \textbf{SW-CAST-5} & 83.78 & 0.442 & --- \\
 & Collin et al.~\cite{collin2025} & 68.1 & 0.70 & $-15.7$ \\
\midrule
Lin 8-fold segment CV & \textbf{SW-CAST-5} & 80.34 & 0.425 & --- \\
 & Lin et al.~\cite{lin2024} & 80.8 & 0.53 & $+0.5$ \\
\bottomrule
\end{tabular}
\end{table*}

Conceptually, a time-series neural network that operates directly at 1~AU differs from our inverse-HUXt rotation-lookback framework primarily in forecast structure, not in data requirements. Both use only in-situ solar-wind observations. The 1~AU time-series network maps past measurements directly to the forecast. It therefore has no inner boundary and no physics-based propagation model. It captures coronal-hole recurrence only partly, can incorporate CMEs only with difficulty, and carries a high risk of learning little more than autocorrelation. Our framework instead reconstructs a physical inner boundary at \(21.5\,R_\odot\) and propagates it forward with HUXt. This approach is well suited to coronal-hole recurrence. It also provides a natural interface for explicit CME insertion and reduces the risk of learning pure autocorrelation. The cost is a slightly more involved operational pipeline. Because the boundary is physical, it can be validated directly against independent reconstructions and retains high physical interpretability.

A one-day lead is physically inaccessible to any inner-boundary reconstruction: the corotation-back field itself embeds observations up to one transit time (\(\tau\approx2.0\)--\(5.6\)~d) past its nominal date, so the freshest usable input for any honest forecast is at least \(\tau_{\max}+2\)~days old. SW-CAST produces its 1~AU forecasts at leads of 5--14~days under this constraint, using only past observations.

\section{Discussion and conclusions}
\label{sec:discussion}
\label{sec:conclusion}

Our experiments test whether inverse-backmapped in-situ solar-wind observations alone can specify the HUXt inner boundary at \(21.5\,R_\odot\) and still forecast 1~AU conditions without using future information. The results support three conclusions. First, the backmapped boundary provides a physical forecast product that HUXt can propagate to Earth. Second, strict causality is a quantitative requirement, not a formality: the corotation-back field embeds observations up to one transit time past its nominal date, and offsets that ignore this delay overstate the boundary skill by \(\sim\)5~km~s\(^{-1}\). Third, a single corotation-back branch keeps the operational forecast simple and causal, while preserving a natural interface for CME insertion.

Experiments~2--4 test each design choice. The results favor a simple configuration: one corotation-back branch and a 27-day input history. Longer histories help up to about one Carrington rotation: the depth ablation is essentially flat at this radius (\(57.6\)--\(58.5\)~km~s\(^{-1}\) across \(N=3\)--\(27\)), and the correlation stays at \(0.49\)--\(0.50\) on the SC25 test set. The recent corotation-back profiles carry most of the predictive signal at \(21.5\,R_\odot\), and lead-27 predictions regress toward the mean (Figure~\ref{fig:scatter}). A 27-day window therefore captures coronal-hole recurrence without diluting the signal.

The propagation ceiling delimits what the network itself must contribute. Propagating the true backmapped boundary through HUXt---zero forecast error---already incurs a 1~AU RMSE of \(32.6\)~km~s\(^{-1}\) (CC \(0.928\)) against OMNI; SW-CAST-5 reaches \(76.6\)~km~s\(^{-1}\) (CC \(0.447\)), leaving a residual gap of \(\sim\)44~km~s\(^{-1}\) in RMSE and \(\sim 0.48\) in CC. Because the backmapping, ICME removal, HUXt propagation, and verification target are shared by the ceiling and the forecast, this gap is attributable to the network's own reconstruction of the stream pattern---its amplitude and phase---and it is the quantity that any further model improvement must reduce. The mean/anomaly decomposition loss (Section~\ref{sec:methods:nn_training}) targets exactly these two aspects of the residual. Reducing this gap is the central goal of future work; the most promising route, discussed later in this section, is to combine the backmapped profiles with PFSS/PFCS-derived magnetic predictors in a hybrid model.

We therefore adopt the single corotation-back branch as the operational model family, deployed at the honest offsets of Table~\ref{tab:offsets}. SW-CAST-5 (offset 12) gives a strictly causal 5-day forecast at \(76.6 \pm 0.7\)~km~s\(^{-1}\) (CC \(0.447\)) at 1~AU. SW-CAST-7 (offset 14) is statistically indistinguishable from it over three seeds (paired difference \(-0.3 \pm 0.2\)~km~s\(^{-1}\)), and a single-seed SW-CAST-14 run lies within the same scatter. At a 27-day lead the forecast departs from the propagation ceiling even more in correlation (\(0.335\) vs \(0.928\)) than in RMSE (\(80.5\) vs \(32.6\)~km~s\(^{-1}\)); we therefore limit operational claims to leads of 14 days or less.

The single-branch design also clarifies how SW-CAST can support transient forecasting. A purely data-driven 1~AU model maps past observations directly to future Earth conditions, so it has no inner boundary into which a new CME can be inserted. SW-CAST instead predicts a physical \(21.5\,R_\odot\) profile. HUXt can propagate that background and any specified transient together~\cite{owens2020huxt}.

The May 2024 superstorm tests this pathway. The event produced the strongest geomagnetic storm of SC25, with Dst \(\sim -412\)~nT~\cite{yasyukevich_extreme_2025}. It was driven by CMEs from active regions 13664 and 13665, not by the ambient corotating wind. The SW-CAST-5 boundary for the storm week is therefore flat, with speeds of \(\sim\)305--\(365\)~km~s\(^{-1}\) at all longitudes. Propagating this ambient boundary alone misses the shock: the 1~AU RMSE against raw ICME-intact OMNI reaches \(170.4\)~km~s\(^{-1}\), and the correlation falls to \(-0.308\) (Figure~\ref{fig:superstorm}, orange curve).

We then insert the six DONKI/GCS cone CMEs listed in Table~\ref{tab:may2024_cmes}, following the compilation of Thampi et al.~\cite{thampi2025}, at the \(21.5\,R_\odot\) boundary and propagate them with the SW-CAST-5 background. The run reproduces the observed surge. The model peak reaches \(876.1\)~km~s\(^{-1}\) at 2024-05-11 23:00~UT, \(2\)~hours before the OMNI maximum of \(1006\)~km~s\(^{-1}\) at 2024-05-12 01:00~UT. Over May 2024, the RMSE falls from \(170.4\) to \(73.3\)~km~s\(^{-1}\), and the correlation rises from \(-0.308\) to \(0.890\).

This case study shows the value of a physical inner boundary, but it also marks the limit of the present work. The CME parameters come from a post-event catalogue, and the cones use simplified geometry. The experiment therefore tests coupled ambient--transient propagation, not autonomous CME detection or parameter forecast. Future work must connect SW-CAST to real-time CME catalogs, ensemble parameter estimation, and probabilistic arrival-time forecasts.

SW-CAST currently forecasts the inner boundary using only inverse-backmapped in-situ observations. The same backmapped boundary can also strengthen magnetogram-driven models. PFSS/PFCS calculations provide the magnetic quantities required by WSA, especially the flux-tube expansion factor and the angular distance to the nearest coronal-hole boundary. Comparing WSA-derived speeds with backmapped speeds gives a direct way to calibrate the empirical WSA mapping, rather than treating its parameters as fixed.

A hybrid model could then use the WSA profile as a physical prior and let SW-CAST learn the residual correction. In this form, magnetic predictors help when coronal-hole evolution, emerging active regions, or polar-field changes break simple corotation, while backmapped observations keep the boundary tied to the solar wind actually seen at 1~AU. If the magnetic inputs do not improve out-of-sample skill, SW-CAST-5 remains the simpler operational baseline. This direction would combine the strengths of both approaches: magnetic models supply physically motivated predictors, and inverse-HUXt backmapping supplies an observational anchor for calibration and validation.

\subsection{Limitations}
\label{sec:disc:limitations}

The pipeline has six main limitations. First, the evaluation covers 1996--2025, spanning SC23--SC25. This sample includes three cycles, but it does not guarantee skill under unusual future conditions, such as prolonged minima, strong polar-field reversals, or intervals with degraded OMNI coverage.

Second, the corotation-back reconstruction assumes that solar-wind structures rotate rigidly with the Sun between observations. This assumption works for recurrent coronal-hole streams, but it can fail when coronal holes emerge, decay, or shift rapidly, especially on the far side of the Sun.

Third, HUXt is a reduced-physics model. It treats the wind as independent radial columns and neglects magnetic forces, pressure gradients, and full three-dimensional MHD coupling. Our tiled-boundary propagation protocol extracts the equilibrium response to each daily profile (Section~\ref{sec:methods:forward}); it does not simulate the day-scale arrival-time jitter of individual streams, and it can sharpen transitions during complex CIR or CME interactions.

Fourth, the CME demonstration relies on externally supplied CME parameters. SW-CAST forecasts the ambient boundary, but it does not yet detect CMEs, predict their speeds, widths, or directions, nor quantify their arrival-time uncertainty.

Fifth, the causal offsets depend on the assumed 1-day OMNI latency and 1-day safety margin, and on the slow-wind transit time \(\tau_{\max}=5.6\)~d; per-longitude offsets could recover part of the boundary skill at short leads. The horizon results at leads 14 and 27 rest on single-seed runs, and our verification uses daily-mean OMNI, which lowers RMSE relative to hourly-cadence studies.

Sixth, the present system is deterministic. It does not provide calibrated uncertainty estimates; ensemble training and probabilistic verification are natural extensions.

\subsection{Concluding remarks}

We introduced SW-CAST, a Transformer-based pipeline that forecasts the solar wind at 1~AU by reconstructing the HUXt inner boundary at $21.5~R_\odot$ from inverse-backmapped in-situ observations. The strictly causal single branch shows what can be forecast from past observations alone. SW-CAST-5 delivers a strictly causal 5-day 1~AU solar-wind forecast with RMSE $76.6 \pm 0.7$~km~s$^{-1}$ (correlation $0.45$, daily-mean OMNI) on the out-of-sample SC25 test set---still $\sim$44~km~s$^{-1}$ above the reconstruction-only ceiling ($32.6$~km~s$^{-1}$, CC $0.928$) set by driving forward HUXt with the true inverse-backmapped boundary, so that the gap isolates the network's own boundary-forecast error---while producing a physical $21.5~R_\odot$ boundary; the skill is statistically flat across leads of 5--7~days (three seeds) and, on a single seed, at 14~days. The May 2024 superstorm shows that this boundary can be coupled to HUXt and cone CMEs to reproduce a transient event. The pipeline requires no magnetograms, runs in seconds, and extends the usable record to 1996. Future work should add ensemble uncertainty, real-time CME parameter estimation, and probabilistic arrival forecasts.

\section*{Acknowledgements}
This work was supported by the Russian Science Foundation under grant no.~26-12-00070, \url{https://rscf.ru/en/project/26-12-00070/}. The authors thank the Yandex School of Data Analysis for providing free experimental infrastructure and technical support for this research. No separate funding was received for this support.
\bibliographystyle{unsrtnat}
\bibliography{article}

\end{document}